\documentclass[aps,prd,twocolumn,superscriptaddress,nofootinbib]{revtex4-2}

\usepackage[T1]{fontenc}
\usepackage[american]{babel}
\usepackage{epsfig}
\usepackage{xspace}
\usepackage{graphicx}
\usepackage{booktabs}
\usepackage{multirow}
\usepackage{dcolumn}
\usepackage{amsmath}
\usepackage[dvipsnames]{xcolor}
\usepackage{subfigure}
\usepackage{mathtools}
\usepackage{amsfonts}
\usepackage{amssymb}
\usepackage{epstopdf}
\usepackage{siunitx}
\usepackage{braket}
\usepackage{enumitem}
\usepackage{soul}
\usepackage{color}
\usepackage{pifont}
\usepackage[normalem]{ulem}
\usepackage{orcidlink}

\usepackage{hyperref}
\hypersetup{
	colorlinks=true, 
	linkcolor=blue, 
	citecolor=Red}

\begin{document}

\title{Quantum Complementarity as a Probe of Neutrino-Environment Entanglement and Decay-Induced CP Violation}

\author{Rajrupa Banerjee\,\orcidlink{0009-0009-4985-6217}}
\email{rajrupab@iitbhilai.ac.in}
\affiliation{Department of Physics, Indian Institute of Technology Bhilai, Durg 491001, India}

\author{Chinmay Dwibedi\,\orcidlink{0009-0005-8628-6218}}
\email{chinmaydwibedi@iitbhilai.ac.in}
\affiliation{Department of Physics, Indian Institute of Technology Bhilai, Durg 491001, India}

\author{Prasanta K. Panigrahi\,\orcidlink{0000-0003-1365-5252}}
\email{panigrahi.iiser@gmail.com}
\affiliation{Center for Quantum Science and Technology, Siksha ’O’ Anusandhan, Bhubaneswar-751030, India}

\author{Sudhanwa Patra\,\orcidlink{0000-0002-7469-2279}}
\email{sudhanwa@iitbhilai.ac.in}
\affiliation{Department of Physics, Indian Institute of Technology Bhilai, Durg 491001, India}

\begin{abstract}
We establish a generalized wave--particle--entanglement triality relation for two-flavor relativistic neutrino oscillations in the presence of invisible decay, described by a non-Hermitian effective Hamiltonian. By embedding the active neutrino flavor modes and the unobserved decay environment in a three-qubit Hilbert space, we describe the evolving state as a single-excitation $W$ state and reconstruct its decay-modified Bloch vector. 
We show that this non-unitary evolution leads to a departure from the standard pure-state duality relation. Using the Peres--Horodecki positive partial transpose (PPT) criterion, we establish that this departure is accompanied by entanglement between the neutrino and its decay environment. We quantify neutrino--environment entanglement using bipartite concurrence and linear entropy, which coincide for a pure bipartite state. We demonstrate that this equivalence no longer holds for the decaying neutrino state, with their difference governed by the depletion of the active-flavor probability. We further establish that linear entropy provides the appropriate measure of neutrino--environment entanglement for which the generalized triality relation is recovered.
For the phenomenological demonstration, we consider the Tokai-to-Kamioka (T2K) baseline and show that the generalized triality relation remains satisfied over the entire neutrino energy range relevant to the experiment. Finally, we demonstrate that, even in the absence of a Majorana phase, the off-diagonal decay phase generates CP violation in the two-flavor neutrino sector. This CP violation leads to corresponding asymmetries in both the neutrino oscillation probabilities and the triality components, while the generalized triality relation remains satisfied. Our results establish a direct connection between invisible neutrino decay, neutrino--environment entanglement, and CP violation within a unified wave--particle--entanglement framework.
\end{abstract}

\maketitle

\section{Introduction}
\label{sec:introduction}
The principle of complementarity, lying at the heart of the historic Einstein-Bohr debate on the foundations of quantum mechanics, establishes fundamental limits on the simultaneous manifestation of wave-like and particle-like properties in a quantum system~\cite{Zhang:2024rts}. Einstein challenged the notion that the particle-like and wave-like properties of a quantum system are mutually exclusive, arguing that sufficiently precise measurements could reveal the particle's path without eliminating its interference pattern. Bohr, in contrast, emphasized that the principles of quantum mechanics fundamentally prohibit the simultaneous observation of these two complementary aspects~\cite{Bohr:1935af, Zhang:2024rts}. This qualitative principle was later formulated quantitatively through two complementary measures---particle predictability, $\mathcal{P}^{2}$, and wave visibility, $\mathcal{V}^{2}$~\cite{Wootters:1979zz, greenberger1988}. For an isolated two-level pure quantum state, unitary time evolution preserves the equality between the particle-like and wave-like contributions, expressed through the conventional wave–particle duality relation, $\mathcal{P}^{2}+\mathcal{V}^{2}=1$. Here, $\mathcal{P}^{2}$ quantifies the population imbalance between the two different states, providing a measure of their distinguishability, whereas $\mathcal{V}^{2}$ measures the contrast of the interference pattern and, consequently, the coherence between the two states. 
The standard wave--particle duality relation through $\mathcal{P}^2$ and $\mathcal{V}^2$ is therefore saturated only for pure, isolated quantum systems and together fully accounts for the system's total quantum information. 
 When the system interacts with its surroundings and becomes correlated with additional degrees of freedom, the equality is generally replaced by the inequality $\mathcal{P}^2+\mathcal{V}^2< 1$~\cite{jaeger1995two, englert1996}. This inequality reflects the contribution of quantum correlations that is not accounted for by predictability and visibility alone. A complete description of the quantum information therefore requires an additional term that accounts for the correlations or entanglement shared between the system and other degrees of freedom, thereby extending the conventional duality relation to a triality relation~\cite{Jakob:2007zz}. Another way to extend this duality relation is through introducing a multipath scenario where the entanglement between different paths captures the missing element to restore the triality relation~\cite{Bera:2015wbe, qureshi2017wave, Bagan:2017dtn, PhysRevLett.86.559}. This notion has also been generalized to single-particle (intraparticle) entanglement for quantum optics~\cite{PhysRevLett.99.180404, Aguilar:2020ulf, Pasini:2020xxs, Qian:18, Yang:2025cxy}, where different degrees of freedom of the same quantum system become entangled \cite{PhysRevLett.99.180404}. The concept extends beyond photons to massive particles using Stern-Gerlach setup \cite{Rodriguez:2021ldd}, where a particle’s spin becomes entangled with its spatial degree of freedom. 
In this context, neutrino oscillations provide a natural framework for studying single-particle entanglement, with the wave--particle--entanglement triality relation previously established for three-flavor neutrino oscillations under unitary evolution~\cite{Banerjee:2025vyh}. 

In this context, it is an open avenue to investigate this duality relation when a quantum system interacts with its surroundings and becomes correlated with unobserved degrees of freedom. 
This generalization is particularly relevant for open quantum systems, where the conventional wave–particle duality relation involving only predictability and visibility is insufficient to provide a complete characterization of the quantum state~\cite{Bera:2015wbe, qureshi2017wave, Bagan:2017dtn, PhysRevLett.86.559}. In such systems, tracing out the unobserved degrees of freedom yields a reduced density matrix, for which predictability and visibility alone do not exhaust the quantum information of the system~\cite{Qureshi:2021kgy, Swain:2025otw}. The missing contribution is captured by the linear entropy $\mathcal{E}^{2}$~\cite{PhysRevA.67.022110, PhysRevA.70.052309}, thereby leading to the generalized wave–particle triality relation~\cite{Hill:1997pfa, Roy:2021wcg, Basso:2022ihl},
\begin{equation}
\mathcal{P}^{2}+\mathcal{V}^{2}+\mathcal{E}^{2}=1.
\end{equation}
This conservation relation expresses the distribution of quantum information among three complementary contributions. Predictability, $\mathcal{P}^{2}$, which quantifies the certainty of finding the system in a particular basis state and reflects its particle-like character, visibility, $\mathcal{V}^{2}$, which measures the coherence between the basis states and governs their ability to exhibit interference, thereby representing the wave-like character of the system and entanglement, $\mathcal{E}^{2}$, which quantifies the departure of the reduced state from purity and accounts for correlations established between the system and its environment~\cite{Qureshi:2021kgy, Rungta:2001zcj, Bhaskara:2017uzs}. 

Beyond laboratory-scale interferometric experiments, neutrino oscillations offer a natural setting to explore quantum interference over macroscopic distances. A neutrino produced in a definite flavor state through weak interactions propagates as a coherent superposition of mass eigenstates, acquiring relative phases that give rise to flavor oscillations over long baselines~\cite{SNO:2002tuh, Super-Kamiokande:2002ujc, Bilenky:2004xm, K2K:2006yov, Kayser:2010bj, MINOS:2011amj, DayaBay:2012fng, NOvA:2016vij, DUNE:2020jqi}. Within this framework, two-flavor neutrino oscillation provides a natural realization of a relativistic two-level system (qubit), which allows us to study the wave nature and particle nature of neutrinos within a common framework~\cite{Baumgratz:2013ecx, Roy:2021wcg, Bittencourt:2023asd, PhysRevA.64.042113, PhysRevA.67.022110, PhysRevA.70.052309}. Neutrino oscillations therefore provide a valuable framework for exploring a wide range of quantum-information phenomena, including flavor entanglement~\cite{Blasone:2007wp, Banerjee:2015mha, Blasone:2010ta, Jha:2020dav}, quantum coherence~\cite{PhysRevLett.113.140401, Bittencourt:2023asd, Alok:2025qqr, Bachain:2026xrd}, quantum speed limit~\cite{Bouri:2024kcl, Jha:2024gdq, Jha:2025ekn}, entropic uncertainty relations~\cite{Blasone:2022joq, Cirigliano:2024pnm}, violations of Leggett-Garg inequalities~\cite{Gangopadhyay:2013aha, Formaggio:2016cuh, Gangopadhyay:2017nsn}, and the use of quantum-information measures to investigate non-standard interactions~\cite{Jha:2026jef} and effects of curved spacetime~\cite{Jha:2025ekn}.

However, in the standard two-flavor neutrino oscillation framework, the evolution is governed by a Hermitian Hamiltonian, ensuring unitary evolution and the preservation of the purity of the global neutrino state. Although tracing over one flavor mode can give rise to local intraparticle entanglement, commonly associated with flavor-mode entanglement~\cite{Jakob:2007zz, Bittencourt:2022tcl, Blasone:2010ta, Jha:2024gdq, Jha:2022yik}, the complete two-flavor system remains globally pure. Consequently, the conventional two-component wave–particle duality relation remains saturated under unitary evolution~\cite{Banerjee:2025vyh}. This raises a fundamental question concerning the modification of quantum complementarity in open quantum systems when the dynamics of the neutrino is described by a non-Hermitian effective Hamiltonian associated with the neutrino decay~\cite{Chattopadhyay:2021eba, Dixit:2020ize}. In particular, it is also intriguing to investigate the role of neutrino-environment entanglement in restoring the triality relation. Recent work has shown that, mathematically, introducing a decay Hamiltonian for any two-level system violates the conventional duality relation such that $\mathcal{P}^{d^2}+\mathcal{V}^{d^2}<1$~\cite{Swain:2025otw}. We incorporate this idea in a two-flavor neutrino system and introduce the decay Hamiltonian to investigate the violation of the duality relation and the quantum correlation of the two-flavor neutrino system to the environment that leads to the triality relation.

Following the density matrix formalism, in this work we show that when invisible neutrino decay is introduced, the two-flavor neutrino system can no longer be described as an isolated quantum system. Since the density matrix constructed from the active-flavor amplitudes is no longer trace-preserving, it reflects the loss of probability from the neutrino sector. Therefore, this description alone is insufficient to capture the associated information deficit arising from the non-unitary evolution and its connection to the unobserved decay degrees of freedom. In this work, to address this limitation, we extend the description to an open quantum system by incorporating the two active neutrino flavor modes and the collective invisible decay environment into a composite three-qubit Hilbert space.

The primary contributions of the present work are fourfold. First, we develop a system-environment description of neutrino decay by introducing an environmental ancilla to obtain the trace-preserving nature of the neutrino subsystem. 
In this framework, invisible decay transfers the neutrino subsystem to the two-mode active-flavor vacuum state $\vert{}00\rangle_S$, while exciting the environmental ancilla to $\vert{}1\rangle_E$. Consequently, the composite system  
evolves into a normalized single-excitation $W$ state; however, it fails to satisfy the duality relation.
Next, we establish neutrino–environment entanglement using the Peres–Horodecki (PPT) criterion, demonstrating that neutrino decay generates quantum entanglement between two-flavor neutrino systems and the decay environment~\cite{Zyczkowski:1998yd, Vidal:2002zz}. This links the decay-induced departure from pure-state wave–particle duality to the emergence of environmental correlations.

Third, we compare the bipartite concurrence $(C_{S|E}^{2})$~\cite{Wootters:1979zz} with the linear entropy $(\mathcal{E}^{d^2})$ of the reduced neutrino state. Although these measures coincide for a pure bipartite state, they differ in the presence of decay. As the linear entropy also accounts for both entanglement and the probability leakage into the vacuum sector, we show that linear entropy is more efficient than concurrence in restoring the generalized triality relation. Also, we demonstrate that the difference between duality and triality is directly related to the difference between the squared radii of the unit and decay-modified Bloch spheres.
Finally, we extend the analysis to the antineutrino scenario ($\mathcal{\bar{P}}$, $\mathcal{\bar{V}}$, $\bar{\mathcal{E}}$), where we show that even in the absence of Majorana-phase contributions, the off-diagonal phase of the decay Hamiltonian can generate CP violation in two-flavor neutrino oscillation, resulting in an asymmetry in the triality components.  Moreover, the three triality asymmetries satisfy the exact conservation relation $\Delta\mathcal{P}^{d^2}(E)+\Delta\mathcal{V}^{d^2}(E)+\Delta\mathcal{E}^{d^2}(E)=0$. We further examine the implications of the triality relation for neutrino and antineutrino oscillations at the T2K baseline~\cite{T2K:2011ypd}. The relation remains satisfied throughout the experimentally relevant energy range, including the first oscillation maximum at $(E\simeq 0.6~\text{GeV})$. We also investigate the decay-induced CP asymmetries in the oscillation probabilities $((\Delta P_{\mu e}^{d}), (\Delta P_{\mu\mu}^{d}))$ and the triality components $((\Delta\mathcal{P}^{d^2})$, $(\Delta\mathcal{V}^{d^2})$, $(\Delta\mathcal{E}^{d^2}))$, defined by the corresponding neutrino–antineutrino differences. These asymmetries satisfy the exact conservation relation
with their most pronounced features occurring near the first oscillation maximum. 

The paper is organized as follows. In Sec.~\ref{sec:generalised_triality}, we develop the density-matrix and Bloch-vector formalism for a general two-level quantum system and derive the expressions for predictability, visibility, and linear entropy. In Sec.~\ref{sec:triality_nodecay}, we apply this framework to unitary two-flavor neutrino oscillations in vacuum. In Sec.~\ref{sec:triality_decay}, we introduce invisible neutrino decay via a non-Hermitian effective Hamiltonian and establish the neutrino--environment entanglement via the PPT criterion, and derive the exact relation between linear entropy and the bipartite concurrence. In Sec.~\ref{sec:CP}, we analyse the decay-induced CP asymmetries. In Sec.~\ref{sec:result}, we present the Bloch-sphere trajectories and numerical results for the T2K baseline, analyzing both the energy dependence and the $\xi$-phase profiles of the triality CP asymmetries. Finally, Sec.~\ref{sec:conclusion} summarizes our conclusions and discusses future extensions.
\section{Generalised description of the triality condition}
\label{sec:generalised_triality}
To provide a basis-independent characterization of the complementary relation for a two-level system, we first formulate the triality condition within the density-matrix framework. In particular, the density matrix can be parametrized in terms of the Bloch-vector components, $P_1$, $P_2$, and $P_3$, and takes the form
\begin{equation}
\rho=\frac{1}{2}(\mathbb{I}+\sigma\cdot\vec{P})=
\frac{1}{2}
\begin{pmatrix}
1+P_3 & P_1-iP_2\\
P_1+iP_2 & 1-P_3
\end{pmatrix}.
\label{eq:rho_bloch_triality}
\end{equation}
The diagonal elements of Eq.~\eqref{eq:rho_bloch_triality} describe the population distribution between the two states, indicating the extent to which one state is more likely to be observed than the other. This imbalance is quantified by the predictability \(\mathcal{P}^2\).
For an $n$-level system, the predictability is defined in terms of the diagonal elements of the density matrix as \cite{PhysRevA.70.062107, PhysRevA.64.042113, Bittencourt:2023asd}
\vspace{-0.3cm}
\begin{equation}
\mathcal{P}^2=
\frac{n}{n-1}\sum_{i=1}^{n}\rho_{ii}^{\,2}
-\frac{1}{n-1}.
\label{eq:general_predictability}
\end{equation}
Substituting the Bloch representation from Eq.~\eqref{eq:rho_bloch_triality}, the predictability for the two-level system reduces to the expression 
\vspace{-0.3cm}
\begin{equation}
\mathcal{P}^2=P_3^2.
\label{eq:P_bloch}
\end{equation}
On the other hand, the off-diagonal elements of Eq.~\eqref{eq:rho_bloch_triality} describe the coherence between the two states and determine the visibility $\mathcal{V}^2$, which quantifies the wave-like character of the quantum mechanical state.
For an $n$-level system, $\mathcal{V}^2$ is given by~\cite{PhysRevA.70.062107, PhysRevA.64.042113, Bittencourt:2023asd,Roy:2021wcg,Bittencourt:2023asd}
\begin{equation}
\mathcal{V}^2=
\frac{n}{n-1}
\sum_{i\neq j}|\rho_{ij}|^2.
\label{eq:general_visibility}
\end{equation} 
Using  Eq.~\eqref{eq:rho_bloch_triality}, $\mathcal{V}^2$ can be represented in terms of the Bloch vectors as
\begin{equation}
\mathcal{V}^2=P_1^2+P_2^2.
\label{eq:V_bloch}
\end{equation}
The predictability and visibility therefore probe the longitudinal component \(P_3\) and the transverse components \(P_1\) and \(P_2\) of the Bloch vector, respectively. On the other hand, to quantify the mixedness of a given state $\rho$, we consider the linear entropy $\mathcal{E}$, which is based on the purity, and for an n-level system is~\cite{PhysRevA.67.022110, PhysRevA.70.052309}
\begin{equation}
\mathcal{E}^2=
\frac{n}{n-1}
\left[1-\operatorname{Tr}(\rho_r^2)\right].
\label{eq:linear_entropy}
\end{equation}
Where $\rho_r$ is the reduced density matrix. For the two-level system, $n=2$, and therefore
\begin{equation}
\mathcal{E}^2
=
2\left[1-\operatorname{Tr}(\rho_r^2)\right]
\label{eq:purity_bloch}
\end{equation}
Hence, the generalized triality relation takes the form
\begin{equation}
\mathcal{P}^2+\mathcal{V}^2+\mathcal{E}^2=1.
\label{eq:generalised_triality}
\end{equation}
Eq.~\eqref{eq:generalised_triality} provides a compact description of the quantum-information distribution of the two-level mixed system. This generalized form therefore accommodates mixed state evolution by including the contribution associated with the linear entropy. In the next section, we extend this formalism to a two-flavor neutrino system, considering both the pure state evolution and the effects of the decay Hamiltonian.
\section{Triality in two-flavor neutrino oscillations without decay}
\label{sec:triality_nodecay}
We consider an ultra-relativistic, left-handed neutrino with flavor $\alpha=e,\mu$ and momentum $p$. Within this limit, the propagation time has been identified with the baseline, $t\simeq L$.
To formulate the two-flavor neutrino system in a quantum-information
framework, we embed the single-particle flavor space into a
two-qubit Hilbert space. The $\nu_e$ and $\nu_\mu$ flavor states are
represented as~\cite{Blasone:2007vw, Jha:2020dav}
\begin{equation}
|\nu_\mu\rangle
=
|1\rangle_\mu\otimes|0\rangle_e
\equiv |10\rangle,
\qquad
|\nu_e\rangle
=
|0\rangle_\mu\otimes|1\rangle_e
\equiv |01\rangle,
\label{eq:7}
\end{equation}
which defines the physical neutrino subspace spanned by the two single-excitation states $|10\rangle$ and $|01\rangle$. For an initially produced muon-flavor neutrino, 
the evolved state can be written as
\begin{equation}
\begin{split}
|\nu_\mu(L)\rangle
={}&
\left(
e^{-i\varphi}\cos^2\theta
+
\sin^2\theta\,
\right)|10\rangle
\\
&~~~~~-
\sin\theta\cos\theta
\left(
1-e^{-i\varphi}
\right)|01\rangle\\
&=\tilde{U}_{\mu \mu}|10\rangle+\tilde{U}_{\mu e}|01\rangle .
\end{split}
\label{eq:evolved_muon_state}
\end{equation}
Where $\varphi=\Delta m^{2}L/2E$, with $\Delta m^2$ as the mass-squared difference, L being the baseline length, and E being the neutrino energy. Constructing the density matrix  from Eq.~\eqref{eq:evolved_muon_state}  for the time evolves state $\ket{\nu_\mu (t)}$ takes the form,
\begin{equation}
	\rho_{\mu e}^v(t)
    =\begin{pmatrix}
	    \rho_{11}^v & \rho_{12}^v\\
        \rho_{21}^v & \rho_{22}^v\\
	\end{pmatrix}=\frac{1}{2}\begin{pmatrix}  1 - P_3^v & P_1^v + iP_2^v \\  P_1^v - iP_2^v & 1 + P_3^v \end{pmatrix}~,
	\label{eq:8}
\end{equation}
where, $P_1^v = -\sin(4\theta)\sin^2\left(\frac{\varphi}{2}\right)$, $P_2^v = -\sin(2\theta)\sin\varphi$ and $P_3^v = 1 - 2\sin^2(2\theta)\sin^2\left(\frac{\varphi}{2}\right)$ denotes the Bloch vector components in absence of decay. Here, the superscript $v$ denotes vacuum evolution.
The diagonal elements, $\rho_{11}^{v}$ and $\rho_{22}^{v}$, of the density matrix in Eq.~\eqref{eq:8} correspond to the appearance ($P_{\mu e}$) and disappearance ($P_{\mu\mu}$) probabilities,
\begin{equation}
\begin{split}
    P_{\mu\mu}=\rho_{11}^v=1-\sin^{2}{2\theta}\sin^{2}{\frac{\varphi}{2}},~
    P_{\mu e}=\rho_{22}^v=\sin^{2}{2\theta}\sin^{2}{\frac{\varphi}{2}}~,
\end{split}
 \end{equation}
while the off-diagonal elements, $\rho_{12}^{v}$ and $\rho_{21}^{v}$, describe the quantum coherence between the two flavor states. 
Using the definition of $\mathcal{P}^2$ in Eq.~\eqref{eq:P_bloch}, the predictability for two-flavor neutrino oscillations in vacuum takes the form,
\begin{equation}
    \mathcal{P}=
    P_3^v=
    \left|P_{\mu\mu}-P_{\mu e}\right| =
    \left|1-2\sin^2 2\theta\,\sin^2{\frac{\varphi}{2}}\right|.
\label{eq:predictability_v}
\end{equation}
In terms of the two-flavor transition probabilities, $\mathcal{P}^2$ is maximal when one flavor dominates completely and vanishes when the two flavors are equally populated. 
The flavor predictability has a direct experimental interpretation in long-baseline neutrino oscillation experiments. The oscillation probabilities govern the event rates in the muon disappearance ($\nu_\mu\to\nu_\mu$) and electron appearance ($\nu_\mu\to\nu_e$) channels. Consequently, the difference between these probabilities reflects the imbalance between the two channels. $\mathcal{P}^2$, therefore, reaches its maximum when one flavor channel dominates and vanishes when both channels have equal probabilities, indicating maximum flavor uncertainty.
 
Using the density-matrix elements given in Eq.~\eqref{eq:8} and the definition of visibility in Eq.~\eqref{eq:V_bloch}, we obtain the expression for the visibility of two-flavor neutrino oscillations in vacuum as
\begin{equation}
    \mathcal{V}^2
    ={P_1^v}^2+{P_2^v}^2=4|\rho_{e\mu}^v|^2=
   4 P_{\mu e}P_{\mu\mu}.
   \label{eq:visibility_v}
\end{equation}
Combining Eq.~\eqref{eq:predictability_v} and ~\eqref{eq:visibility_v}, we find that, under unitary evolution, predictability and visibility together account for the total quantum information of the two-flavor neutrino system, satisfying the standard wave--particle duality relation.
\begin{equation}
    {P_1^v}^2+{P_2^v}^2+{P_3^v}^2=\mathcal{P}^2+\mathcal{V}^2=1.
\label{eq:duality_v}
\end{equation}
An increase in predictability, corresponding to a stronger dominance of one flavor over the other, is accompanied by a reduction in visibility, while their combined contribution remains constant under unitary evolution. 
It is worth noting here that in the unitary limit, the full two-flavor neutrino state remains pure, and its global linear entropy therefore vanishes. This confirms that the complete neutrino system evolves without any loss of purity. However, when the flavor modes are treated as subsystems in the occupation-number representation, tracing over the $\nu_\mu$ mode yields the reduced density matrix $\rho_e^v$ of the $\nu_e$ mode. The corresponding linear entropy,
\begin{equation}
    \mathcal{E}^2(\rho_e^v)
=2\left[1-\mathrm{Tr}\left((\rho_e^v)^2\right)\right],
\end{equation}
is nonzero and coincides with the visibility given in Eq.~\eqref{eq:visibility_v}, namely $4P_{\mu\mu}P_{\mu e}$~\cite{Blasone:2007vw, Jha:2020dav}.
The wave--particle duality relation also admits a geometric interpretation in terms of the Bloch-vector radius, $R^v$. For a pure state evolving unitarily, the radius is determined by the combined contributions of predictability and visibility and is given by
\begin{equation}
    R^{v}=\sqrt{\mathcal{P}^2+\mathcal{V}^2}.
\label{eq:R_v}
\end{equation}
Since $\mathcal{P}^2+\mathcal{V}^2=1$, the Bloch vector retains unit radius and stays on the surface of the Bloch sphere, reflecting the conservation of total quantum information under unitary evolution. In the following section, we investigate the modifications to the triality relation arising from the inclusion of a decay Hamiltonian.
\section{Triality condition With decay}
\label{sec:triality_decay}
The standard neutrino oscillation framework assumes a Hermitian Hamiltonian and unitary evolution. The inclusion of invisible decay through an effective non-Hermitian Hamiltonian leads to a non-unitary evolution of the neutrino system. 
We introduce the decay contribution through the matrix~\cite{Chattopadhyay:2021eba, Dixit:2020ize}
\begin{equation}
\frac{\Gamma}{2}
=
\begin{pmatrix}
b_1 & \dfrac{\eta}{2}e^{i\xi}\\[4pt]
\dfrac{\eta}{2}e^{-i\xi} & b_2
\end{pmatrix},
\label{eq:decay_matrix}
\end{equation}
where $b_1$ and $b_2$ characterize the diagonal decay contributions,
while $\eta$ and $\xi$ parameterize the off-diagonal coupling and
its associated phase, respectively.

The decay-modified effective Hamiltonian governing the propagation of the unstable two-flavor neutrino system is obtained by incorporating the non-Hermitian decay term into the vacuum Hamiltonian in the mass basis, $H_d=H_m-i\frac{\Gamma}{2}$.
Inclusion of the decay Hamiltonian therefore modifies the time-evolved electron and muon flavor state as 
\begin{equation}
\begin{split}
	\ket{\nu_{\mu}^d(L)}& =e^{-bL}\big[(e^{-i\varphi }\cos^{2}{\theta}+\sin^{2}{\theta})\\
	&+(1-e^{-i\varphi })\sin{2\theta}(\frac{i\eta}{\Delta_{d}}\cos{\xi})\big]\ket{\nu_{\mu}(0)}\\
	& +e^{-bL}\big[-\sin{\theta}\cos{\theta}(1-e^{-i\varphi })\\
	& +\frac{i\eta}{\Delta_{d}}(1-e^{-i\varphi })(\cos{2\theta}\cos{\xi}+i\sin{\xi})\big]\ket{\nu_{e}(0)}\\
	& =\tilde{U}^{d}_{\mu \mu}\ket{\nu_{\mu}(0)}+\tilde{U}^{d}_{\mu e}\ket{\nu_{e}(0)}
    \label{eq:state_decay}.
\end{split}	
\end{equation}
Constructing the density matrix from Eq.~\eqref{eq:state_decay}, we find that the non-unitary evolution leads to \(\mathrm{Tr}[\rho]<1\) and \(\mathrm{Tr}[\rho^2]\neq\mathrm{Tr}[\rho]\). These deviations indicate the loss of purity of the neutrino state. Consequently, the total active-flavor probability is no longer conserved, as quantified by the following expression,
\begin{align}
P_{\mu \mu}^d
&= e^{-2bL}\big[
1-\sin^2 2\theta\sin^2\frac{\varphi }{2}
-2\frac{\eta}{\Delta_d}\sin 2\theta\sin\varphi \cos\xi
\big],\nonumber\\
P_{\mu  e}^d
&= e^{-2bL}\big[
\sin^2 2\theta\sin^2\frac{\varphi }{2}
+4\frac{\eta}{\Delta_d}\sin 2\theta
\sin^2\frac{\varphi }{2}\sin\xi
\big].
\label{eq:neutrino_probability_decay}
\end{align}
This provides a natural extension to treat the two-flavor neutrino system as an open quantum system.  
To account for the decay product, we introduce the decay environment also as a two-level Hilbert space $\mathcal{H}_E$ spanned by the orthogonal environment basis $\ket{0}_E$ and $\ket{1}_E$. The subscript $E$ here stands for the environment. $\ket{0}_E$ represents the environmental vacuum state with no decay products in the environment, whereas $\ket{1}_E$ denotes the decay state that contains collective states of invisible decay products. The total composite Hilbert space therefore consists of a three-qubit Hilbert space 
\begin{equation}
\mathcal{H}_{SE}=\mathcal{H}_{S}\otimes\mathcal{H}_E=\mathcal{H}_e\otimes\mathcal{H}_\mu\otimes\mathcal{H}_E~, 
\end{equation}
in the occupation number basis. 
Here, the subscript $S$ denotes the Hilbert space of the system, comprising the two neutrino flavor states.
At $t=0$, in the presence of an undecayed environment, an initial flavor state $\nu_\mu$ is produced as a separable state or product state, $\ket{\psi_{SE}(0)}=\ket{\nu_\mu(0)}_S\otimes\ket{0_E}=\ket{10}_S\otimes\ket{0}_E=\ket{100}$. 
Under unitary evolution in the extended neutrino--environment Hilbert space, the probability depleted from the flavor sector of the neutrino is transferred to the decay channel $\ket{00}_S\otimes\ket{1}_E$. The corresponding decay probability, $P_{D}(t)$ is therefore given by
\begin{equation}
    P_{D}(t)=1-({P_{\mu\mu}^d+P_{\mu e}^d})=1-P_{tot}
    \label{eq:P_D}
\end{equation}
Consequently, the time-evolved state becomes,
\begin{equation}
\begin{split}
    \ket{\psi_{SE}(t)} &=\big(\tilde{U}^d_{\mu\mu}(t)\ket{10}_S+\tilde{U}^d_{\mu e}\ket{01}_S\big)\otimes\ket{0}_E\\
    & ~~~~~~~~~~~~~~+\sqrt{1-P_{tot}}\ket{00}_S\otimes\ket{1}_E
\end{split}
\end{equation}
In the three-qubit basis, this takes the single-excitation W-state form expressed as,
\begin{equation}
    \begin{split}
    \ket{\psi_{SE}(t)} &=\tilde{U}^d_{\mu\mu}(t)\ket{100}+\tilde{U}^d_{\mu e}\ket{010}+\sqrt{1-P_{tot}}\ket{001}~,
\end{split}
\end{equation}
Expanding $\ket{\psi_{SE}(t)}\bra{\psi_{SE}(t)}$ yields the explicit form of the density matrix,
\begin{equation}
    \rho_{SE}(t) = \begin{pmatrix} 0 & 0 & 0 & 0 & 0 & 0 & 0 & 0 \\ 0 & P_D & \sqrt{P_D}\,\tilde{U}^{d*}_{\mu e} & 0 & \sqrt{P_D}\,\tilde{U}^{d*}_{\mu\mu} & 0 & 0 & 0 \\ 0 & \tilde{U}^d_{\mu e}\sqrt{P_D} & \vert{}\tilde{U}^d_{\mu e}\vert{}^2 & 0 & \tilde{U}^d_{\mu e}\tilde{U}^{d*}_{\mu\mu} & 0 & 0 & 0 \\ 0 & 0 & 0 & 0 & 0 & 0 & 0 & 0 \\ 0 & \tilde{U}^d_{\mu\mu}\sqrt{P_D} & \tilde{U}^d_{\mu\mu}\tilde{U}^{d*}_{\mu e} & 0 & \vert{}\tilde{U}^d_{\mu\mu}\vert{}^2 & 0 & 0 & 0 \\ 0 & 0 & 0 & 0 & 0 & 0 & 0 & 0 \\ 0 & 0 & 0 & 0 & 0 & 0 & 0 & 0 \\ 0 & 0 & 0 & 0 & 0 & 0 & 0 & 0 \end{pmatrix}
    \label{eq:DM}
\end{equation}
From Eq.~\eqref{eq:DM}, it is straightforward to show that the full composite density matrix  $\rho_{SE}(t)=\ket{\psi_{SE}(t)}\bra{\psi_{SE}(t)}$ behaves as a pure state satisfying the condition $\mathrm{Tr}[\rho_{SE}]=\mathrm{Tr}[\rho_{SE}^2]$, which also accounts for the total probability conservation by the relation $P_{\mu\mu}^d+P_{\mu e}^d+P_{D}=1$. Next, to verify the duality relation in the neutrino system, we construct the reduced density matrix, $\rho_{S}(t)$.
Since the environmental decay products are unobserved, we trace out the environment ($\mathcal{H}_E$) using the orthonormal  environment bases $\{\ket{0}_E,\ket{1}_E\}$ and construct the reduced density matrix, $\rho_S(t)=\mathrm{Tr}_E[\rho_{SE}(t)]$, of the neutrino system, which takes the form,
\begin{equation}
\resizebox{\columnwidth}{!}{$
    \rho_S(t) = \begin{pmatrix} \vert{}\tilde{U}^d_{\mu\mu}\vert{}^2 & \tilde{U}^d_{\mu\mu}\tilde{U}^{d*}_{\mu e} & 0 & 0 \\ \tilde{U}^{d*}_{\mu\mu}\tilde{U}^d_{\mu e} & \vert{}\tilde{U}^d_{\mu e}\vert{}^2 & 0 & 0 \\ 0 & 0 & P_D(t) & 0 \\ 0 & 0 & 0 & 0 \end{pmatrix}
    =\begin{pmatrix} \rho_{11}^d & \rho_{12}^d & 0 & 0 \\ \rho_{21}^d & \rho_{22}^d & 0 & 0 \\ 0 & 0 & P_D(t) & 0 \\ 0 & 0 & 0 & 0 \end{pmatrix}
$}
\label{eq:Reduced_DM}
\end{equation}
The explicit form of the matrix elements of $\rho_S(t)$ is given by the following expression,
\begin{align}
\rho_{11}^d
&= e^{-2bL}\big[
1-\sin^2 2\theta\sin^2\frac{\varphi }{2}
-2\frac{\eta}{\Delta_d}\sin 2\theta\sin\varphi \cos\xi
\big],\nonumber\\
\rho_{22}^d
&= e^{-2bL}\big[
\sin^2 2\theta\sin^2\frac{\varphi }{2}
+4\frac{\eta}{\Delta_d}\sin 2\theta
\sin^2\frac{\varphi}{2}\sin\xi
\big],\nonumber\\
\rho_{12}^d
&= e^{-2bL}\Big[
\frac{1}{2}\sin 4\theta
\sin^2\frac{\varphi}{2}
-\frac{\eta}{\Delta_d}\cos 2\theta
\sin\varphi \cos\xi
\nonumber\\
&\qquad
+2\frac{\eta}{\Delta_d}\cos 2\theta
\sin^2\frac{\varphi}{2}sin\xi
+i(
\frac{1}{2}\sin 2\theta\sin\varphi 
\nonumber\\
&\qquad
+\frac{\eta}{\Delta_d}\sin\varphi \sin\xi
+2\frac{\eta}{\Delta_d}\cos 4\theta
\sin^2\frac{\varphi }{2}\cos\xi)
\Big].
\label{eq:rho11rho22_decay}
\end{align}
Following the standard quantum-state tomography procedure, we express the reduced density matrix \(\rho_S(t)\) in terms of the Pauli operators associated with the flavor states~\cite{James2001, Banerjee:2015mha}, thereby relating the state to experimentally accessible probabilities~\cite{Nielsen2010, James2001}.
For a long-baseline experiment, which probes the single-excitation sector of the flavor subspace spanned by \(\ket{10}_S\equiv\ket{\nu_\mu}_S\) and \(\ket{01}_S\equiv\ket{\nu_e}_S\), we introduce a set of operators \(\{\mathbb{I}, K_i\}\) defined as
\[
\begin{split}
K_1 &= \ket{10}_S\bra{01}_S+\ket{01}_S\bra{10}_S,\\
K_2 &= -i\left(\ket{10}_S\bra{01}_S-\ket{01}_S\bra{10}_S\right),\\
K_3 &= \ket{10}_S\bra{10}_S-\ket{01}_S\bra{01}_S.
\end{split}
\]

These operators act within the single-excitation subspace and provide a convenient representation of the two-flavor system. Their expectation values are directly associated with the corresponding components of the Bloch vector, given by~\cite{James2001, Jakob:2007zz, Basso:2022ihl}
\begin{equation}
\begin{split}
    &\mathrm{Tr}[\rho_S(t)\mathbf{I}] =1,\\ 
    P_{1}^d &=\mathrm{Tr}[\rho_S(t)K_1] =2~\mathrm{Re}(\rho_{12}^d)\\
    P_{2}^d &=\mathrm{Tr}[\rho_S(t)K_2] =2~\mathrm{Im}(\rho_{21}^d)\\ P_{3}^d &=\mathrm{Tr}[\rho_{S}(t)K_3] =\rho^d_{11}-\rho^d_{22}
\end{split}
\end{equation}
Hence, the reduced density matrix $\rho_{S}(t)$ can be written in terms of the Bloch vector in compact form as,
\begin{equation}
    \rho_{\mu e}^d(t) =\frac{1}{2}\begin{pmatrix}  1 - P_3^{d} & P_1^d + iP_2^d \\  P_1^d - iP_2^d & 1 + P_3^d \end{pmatrix}
\label{eq:bloch_decay}
\end{equation}
Substituting the Bloch-vector components $P_i^d$ ($i=1,2,3$) from Eq.~\eqref{eq:bloch_decay} into Eqs.~\eqref{eq:P_bloch} and \eqref{eq:V_bloch}, the predictability and visibility in the presence of decay are obtained as,
\begin{align}
\mathcal{P}^{{d}^{2}}
&= (P_{3}^{d})^{2}
\nonumber\\
&= e^{-4bL}\Big\{
\left[
1-2\sin^2 2\theta
\sin^2\frac{\varphi }{2}
\right]^2
\nonumber\\
&\qquad
-4\frac{\eta}{\Delta_d}\sin 2\theta
\left[
1-2\sin^2 2\theta
\sin^2\frac{\varphi }{2}
\right]
\nonumber\\
&\qquad\quad\times
\left[
2\sin^2\frac{\varphi }{2}\sin\xi
+\sin\varphi \cos\xi
\right]
\Big\},
\label{eq:P2_decay}
\end{align}
\begin{align}
\mathcal{V}^{{d}^{2}}
&= (P_{1}^{d})^{2}+(P_{2}^{d})^{2}
\nonumber\\
&= e^{-4bL}\Big\{
\sin^{2}4\theta\sin^{4}\frac{\varphi }{2}
+\sin^{2}2\theta\sin^{2}\varphi 
\nonumber\\
&\quad
-4\frac{\eta}{\Delta_{d}}\sin4\theta\cos2\theta
\sin^{2}\frac{\varphi }{2}
\nonumber\\
&\qquad\times
\left[
\sin\varphi \cos\xi
-2\sin^{2}\frac{\varphi }{2}\sin\xi
\right]
\nonumber\\
&\quad
+4\frac{\eta}{\Delta_{d}}\sin2\theta
\sin^{2}\varphi \sin\xi
\nonumber\\
&\quad
+8\frac{\eta}{\Delta_{d}}\sin2\theta\cos4\theta
\sin\varphi \sin^{2}\frac{\varphi }{2}\cos\xi
\Big\}.
\label{eq:V2_decay}
\end{align}
Eqs.~\eqref{eq:P2_decay} and \eqref{eq:V2_decay} describe the decay-modified population imbalance and coherence, respectively, retaining terms up to first order in \(\eta/\Delta_d\). In the presence of decay, the Bloch-vector components satisfy
\begin{equation}
   (P_1^d)^2+(P_2^d)^2+(P_3^d)^2=\mathcal{P}^2+\mathcal{V}^2<1,
\label{eq:decay_bloch_length}
\end{equation}
indicating a departure from the pure-state duality relation. The decay-induced damping suppresses the Bloch-vector components \(P_i^d\), reducing its length below unity and shrinking the corresponding Bloch-sphere radius relative to that of unitary evolution. This reduction directly reflects the loss of purity of the neutrino state. Accordingly, the departure from the pure-state duality relation is quantified by the reduced Bloch-vector radius \(R^{d^2}\), such that
\begin{equation}
    1-\left[(P_1^d)^2+(P_2^d)^2+(P_3^d)^2\right]
=1-R^{d^2}.
\label{eq:R^d}
\end{equation}
It is interesting to investigate whether this violation of the duality relation is related to the entanglement between the neutrino and environment. 
Following the PPT criterion, the composite system $\rho_{SE}(t)$ is separable iff the partially transposed operator (where the environment is transposed), $\rho^\mathrm{T}_{S}(t)$, is a positive operator with all positive eigenvalues. Otherwise, the system is entangled with the environment. Taking the partial transpose of the environmental mode from Eq.~\eqref{eq:DM}, the partial transpose matrix, $\rho_{SE}^T(t)$ takes the form,
\begin{equation}
\resizebox{\columnwidth}{!}{$
\rho_{SE}^{T_{E}}(t) =
\begin{pmatrix}
0 & 0 & 0 & \sqrt{P_D}\,\tilde{U}^{d*}_{\mu e} & 0 & \sqrt{P_D}\,\tilde{U}^{d*}_{\mu\mu} & 0 & 0 \\
0 & P_D & 0 & 0 & 0 & 0 & 0 & 0 \\
0 & 0 & |\tilde{U}^d_{\mu e}|^2 & 0 & \tilde{U}^d_{\mu e}\tilde{U}^{d*}_{\mu\mu} & 0 & 0 & 0 \\
\tilde{U}^d_{\mu e}\sqrt{P_D} & 0 & 0 & 0 & 0 & 0 & 0 & 0 \\
0 & 0 & \tilde{U}^d_{\mu\mu}\tilde{U}^{d*}_{\mu e} & 0 & |\tilde{U}^d_{\mu\mu}|^2 & 0 & 0 & 0 \\
\tilde{U}^d_{\mu\mu}\sqrt{P_D} & 0 & 0 & 0 & 0 & 0 & 0 & 0 \\
0 & 0 & 0 & 0 & 0 & 0 & 0 & 0 \\
0 & 0 & 0 & 0 & 0 & 0 & 0 & 0
\end{pmatrix}
$}
\label{eq:Transpost_DM}
\end{equation}
Out of eight eigenvalues of Eq.~\eqref{eq:Transpost_DM}, only four are non-zero,
$P_D(t)$, $1 - P_D(t)$, $+\sqrt{P_D(t)\big[1 - P_D(t)\big]}$, $-\sqrt{P_D(t)\big[1 - P_D(t)\big]}$ out of eight eigenvalues. The partial-transpose density matrix in Eq.~\eqref{eq:Transpost_DM} has only four non-vanishing eigenvalues, given by $P_D(t)$, $1-P_D(t)$, and $\pm\sqrt{P_D(t)[1-P_D(t)]}$, while the remaining eigenvalues vanish. For $0<P_D(t)<1$, the presence of a negative eigenvalue signals the non-positive partial transpose (NPT) of the composite state, thereby establishing quantum entanglement between the two-flavor neutrino system $S$ and the decay environment $E$.
To characterize the quantum correlations between the neutrino subsystem and the decay environment, we employ two complementary measures of entanglement, the squared concurrence, $C^2_{S\vert E}$, and the linear entropy, $\mathcal{E}^{d^2}$.
First, we employ the concurrence measure for bipartite systems introduced by Wootters~\cite{Wootters:1979zz},
 \begin{equation}
     C_{AB}=\max\left(\lambda_1-\lambda_2-\lambda_3-\lambda_4,0\right),
 \end{equation}
where $\lambda_i$ are the eigenvalue the partial transpose matrix ($\rho_{SE}^{T_{E}}(t)$). Applying this measure to the composite system–environment state, we obtain
\begin{equation}
    C_{S|E}^{2}(\rho_{SE}(t))=4P_D(t)\left[1-P_D(t)\right].
    \label{eq:con}
\end{equation}
Quantitatively, the bipartite entanglement between the two-flavor neutrino system $S$ and the decay environment $E$ is characterized by the generalized I-concurrence~\cite{Rungta:2001zcj, Bhaskara:2017uzs},
\begin{equation}
E_{S|E}\big(\rho_{S}(t)\big) = \sqrt{2\Big(1 - \mathrm{Tr}\big[\rho_{S}^{2}(t)\big]\Big)}.
\label{eq:I-concurrence}
\end{equation}
Evaluating $\mathrm{Tr}[\rho_{S}^{2}(t)]$ directly from the $4\times 4$ reduced density matrix $\rho_S(t)$ in Eq.~\eqref{eq:Reduced_DM} 
we obtain
\begin{equation}
\mathrm{Tr}\big[\rho_{S}^{2}(t)\big] 
= R^{d^2}(t) + P_D^2(t) = \big[1 - P_D(t)\big]^2 + P_D^2(t),
\end{equation}
where $R^{d^2}(t) \equiv (P_1^d)^2 + (P_2^d)^2 + (P_3^d)^2 = [1 - P_D(t)]^2$ is the squared Bloch-vector radius. Substituting this into the expression for I-concurrence in Eq.~\eqref{eq:I-concurrence} yields
\begin{equation}
E_{S|E}^{2}\big(\rho_{S}(t)\big) = 2\Big[1 - R^{d^2}(t) - P_D^2(t)\Big] = 4P_D(t)\big[1 - P_D(t)\big],
\label{eq:Icon}
\end{equation}
Comparing Eq.~\eqref{eq:Icon} and Eq.~\eqref{eq:con}, we find that the generalized I-concurrence exactly reproduces the standard concurrence, even in the presence of non-unitary evolution. This agreement shows that, in the present bipartite framework, the generalized I-concurrence reduces to the conventional concurrence. Interestingly, this equivalence remains intact despite the non-unitary nature of the neutrino dynamics.

To further characterize the entanglement, we quantify the system–environment correlations through the linear entropy, denoted by \(\mathcal{E}^{d^2}\).
Evaluating the trace of Eq.~\eqref{eq:bloch_decay} of this two-flavor Bloch state gives
\begin{equation}
\mathrm{Tr}\Big[\big(\rho^d_{\mu e}(t)\big)^2\Big] = \frac{1 + R^{d^2}(t)}{2}.
\end{equation}
Applying this to Eq.~\eqref{eq:linear_entropy} therefore yields
\begin{equation}
\mathcal{E}^{d^2} = 2\Big[1 - \mathrm{Tr}\big((\rho^d_{\mu e}(t))^2\big)\Big] = 1 - R^{d^2}(t).
\end{equation}
Using $\frac{1}{2}C_{S|E}^2(\rho_S(t)) = 1 - R^{d^2}(t) - P_D^2(t)$, the Bloch-sphere linear entropy $\mathcal{E}^{d^2}$ admits the exact decomposition
\begin{equation}
\mathcal{E}^{d^2} 
= \frac{1}{2}\,C_{S|E}^{2}\big(\rho_S(t)\big) + P_D^2(t) 
\end{equation}
This identity clarifies a key distinction between standard bipartite pure states and decaying open quantum systems. While concurrence and linear entropy coincide for a non-decaying two-level system, for a decaying neutrino state, $\mathcal{E}^{d^2}$ differs from $\frac{1}{2}C_{S|E}^2(\rho_S(t))$ by the quadratic depletion term $P_D^2(t)$. Physically, the first term, $\frac{1}{2}C_{S|E}^2(\rho_S(t))$, captures the coherent quantum entanglement generated between the surviving active-flavor branch and the decay environment (which dominates in the weak-decay regime $P_D \ll 1$, where $\mathcal{E}^{d^2} \simeq \frac{1}{2}C_{S|E}^2 \simeq 2P_D$), while the second term, $P_D^2(t)$, accounts for the irreversible depletion of active-flavor population. 
As $P_D \to 1$, this depletion term ensures that $\mathcal{E}^{d^2}$ increases monotonically toward unity as the Bloch vector contracts to the maximally mixed center ($R^{d^2} \to 0$). Both contributions vanish if and only if $P_D(t) = 0$ ($C_{S|E} = 0$), establishing that a non-zero $\mathcal{E}^{d^2}$ in the generalized triality relation,
\begin{equation}
\mathcal{P}^{d^2} + \mathcal{V}^{d^2} + \mathcal{E}^{d^2} = 1,
\label{eq:decay_tria}
\end{equation}
is an exact, monotonic measure of decay-induced non-unitarity and neutrino--environment entanglement. 
Because the decay parameters scale inversely with energy, the linear entropy exhibits a $1/E$ dependency. In the low-energy regime, strong exponential damping drives $\mathcal{E}^{d^2}$ toward its global maximum ($\mathcal{E}^{d^2} \to 1$), whereas in the high-energy regime, decay damping is suppressed and $\mathcal{E}^{d^2}$ decreases toward its minimum, asymptotically recovering pure-state wave--particle duality.
The restoration of the full triality relation demonstrates that the quantum information lost from predictability and visibility is precisely balanced by the entanglement generated through the decay process.
\section{CP Asymmetry}
\label{sec:CP}
Next, we extend our framework to antineutrino propagation and examine the implications of decay-induced CP violation and its effect on predictability, visibility, and entanglement.
The CP asymmetry in the appearance channel, defined as $\Delta P_{\mu e}^d=P_{\mu e}^d-P_{\bar\mu \bar e}^d$, is obtained by reversing the sign of the off-diagonal decay phase, \(\xi\rightarrow-\xi\). The resulting expression retaining terms up to first order in \(\eta/\Delta_d\), is given by,
\begin{equation}
\begin{split}
\Delta P_{\mu e}^d
&=e^{-2bL}\big[
8\frac{\eta}{\Delta_d}\sin 2\theta
\sin^2\frac{\varphi }{2}
\big]\sin\xi.
\label{eq:antineutrino_probability_decay}
\end{split}
\end{equation}
Under this transformation, terms involving \(\cos\xi\) remain unchanged, whereas those involving \(\sin\xi\) reverse sign. Correspondingly, for the antineutrino scenario, the triality parameters are modified as
\begin{equation}
\begin{split}
\bar{\mathcal{P}}^{{d}^{2}}
&= e^{-4bL}\Big\{
\left[
1-2\sin^2 2\theta
\sin^2\frac{\varphi }{2}
\right]^2
\\
&\quad-4\frac{\eta}{\Delta_d}\sin 2\theta
\left[
1-2\sin^2 2\theta
\sin^2\frac{\varphi }{2}
\right]
\\
&\qquad\times
\left[
\sin\varphi \cos\xi
-2\sin^2\frac{\varphi }{2}\sin\xi
\right]
\Big\},
\\
\bar{\mathcal{V}}^{{d}^{2}}
&= e^{-4bL}\Big\{
\sin^{2}4\theta\sin^{4}\frac{\varphi }{2}
+\sin^{2}2\theta\sin^{2}\varphi 
\\
&\quad-4\frac{\eta}{\Delta_d}\sin4\theta\cos2\theta
\sin^{2}\frac{\varphi }{2}
\\
&\qquad\times
\left[
\sin\varphi L\cos\xi
+2\sin^{2}\frac{\varphi }{2}\sin\xi
\right]
\\
&\quad-4\frac{\eta}{\Delta_d}\sin2\theta
\sin^{2}\varphi \sin\xi
\\
&\quad+8\frac{\eta}{\Delta_d}\sin2\theta\cos4\theta
\sin\varphi 
\sin^{2}\frac{\varphi }{2}\cos\xi
\Big\}.
\label{eq:P2V2_antineutrino_decay}
\end{split}
\end{equation}
Correspondingly, the expression for linear entropy, $\bar{\mathcal E}^{{d}^{2}}$ for the antineutrino scenario is given by
\begin{align}
\bar{\mathcal E}^{{d}^{2}}
&=1-\left[
(\bar P_1^d)^2+
(\bar P_2^d)^2+
(\bar P_3^d)^2
\right]
=1-\left(
\bar{\mathcal P}^{{d}^{2}}
+\bar{\mathcal V}^{{d}^{2}}
\right).
\label{eq:E2_antineutrino_decay}
\end{align}
Comparing Eq. (\ref{eq:P2_decay},\ref{eq:V2_decay}) and Eq.~\eqref{eq:P2V2_antineutrino_decay}, we observe a clear distinction in predictability and visibility between the neutrino and antineutrino scenarios. This motivates further investigation of the effect of CP violation on triality parameters. To characterize the differences between neutrino and antineutrino evolution, we define the asymmetries in the triality components $\Delta\mathcal{P}^{{d}^{2}}=\mathcal{P}^{{d}^{2}}-\bar{\mathcal{P}}^{{d}^{2}}$, $\Delta\mathcal{V}^{{d}^{2}}=\mathcal{V}^{{d}^{2}}-\bar{\mathcal{V}}^{{d}^{2}}$ and $\Delta\mathcal{E}^{{d}^{2}}=\mathcal{E}^{{d}^{2}}-\bar{\mathcal{E}}^{{d}^{2}}$. The explicit expression of the same is given by,
\begin{equation}
\begin{split}
    \Delta \mathcal{P}^{{d}^{2}}
&= e^{-4bL}\big[
-16\frac{\eta}{\Delta_d}\sin2\theta
\sin^2\frac{\varphi }{2}
\big]\sin\xi,\\
\Delta \mathcal{V}^{{d}^{2}}
&= e^{-4bL}\frac{\eta}{\Delta_{d}}
\Big[
16\sin4\theta\cos2\theta
\sin^{4}\frac{\varphi }{2}\\
&\qquad\qquad
+8\sin2\theta\sin^{2}\varphi 
\Big]\sin\xi.
\end{split}
\end{equation}
The predictability asymmetry $\Delta\mathcal{P}^{d^2} = \mathcal{P}^{d^2} - \bar{\mathcal{P}}^{d^2}$ quantifies how the flavor-population imbalance differs between neutrinos and antineutrinos. Because the disappearance probability coincides for neutrinos and antineutrinos at first order ($P^d_{\mu\mu} = P^d_{\bar{\mu}\bar{\mu}}$), $\Delta\mathcal{P}^{d^2}$ is directly proportional to the appearance-channel CP asymmetry $\Delta P^d_{\mu e}$ through the relation
\begin{equation}
\Delta\mathcal{P}^{d^2} = \Delta P^d_{\mu e}\big( P^d_{\mu e} + P^d_{\bar{\mu}\bar{e}}-2P^d_{\mu\mu} \big).
\label{eq:P^2_CP}
\end{equation}
Similarly, using $\mathcal{V}^{d^2} = 4P^d_{\mu\mu}P^d_{\mu e}$, the visibility asymmetry $\Delta\mathcal{V}^{d^2}$ directly embeds the signature of CP violation via
\begin{equation}
\Delta\mathcal{V}^{d^2} = 4P^d_{\mu\mu}\,\Delta P^d_{\mu e}.
\label{eq:V^2_CP}
\end{equation}
The entanglement asymmetry, \(\Delta\mathcal{E}^{d^2}\), quantifies the difference in linear entropy between the reduced neutrino and antineutrino states. A nonzero asymmetry indicates that the two sectors undergo different degrees of entanglement with the environment during propagation.
Using Eq.~\eqref{eq:R^d}, we find that the entanglement (linear-entropy) asymmetry, defined as \(\Delta\mathcal{E}^{d^2}=\mathcal{E}^{d^2}-\bar{\mathcal{E}}^{d^2}\), is directly related to the appearance-channel CP asymmetry, \(\Delta P^d_{\mu e}\), through the relation,
\begin{equation}
    \Delta\mathcal{E}^{d^2}
=-\Delta P^d_{\mu e}
\big(2P^d_{\mu\mu}+P^d_{\mu e}+P^d_{\bar{\mu}\bar{e}}\big).
\label{eq:E^2_CP}
\end{equation}
This relation establishes a direct connection between the CP asymmetry in the appearance probability and the difference in mixedness of the two sectors. Furthermore, combining the expressions for \(\Delta\mathcal{P}^{d^2}\), \(\Delta\mathcal{V}^{d^2}\), and \(\Delta\mathcal{E}^{d^2}\) leads to the exact conservation relation
\begin{equation}
    \Delta\mathcal{P}^{d^2}
+\Delta\mathcal{V}^{d^2}
+\Delta\mathcal{E}^{d^2}=0,
\label{eq:triality_decay}
\end{equation}
which preserves the quantum complementarity relation between neutrinos and antineutrinos.
 \begin{figure}[hbt!]
  	\centering
\includegraphics[width=0.50\textwidth]{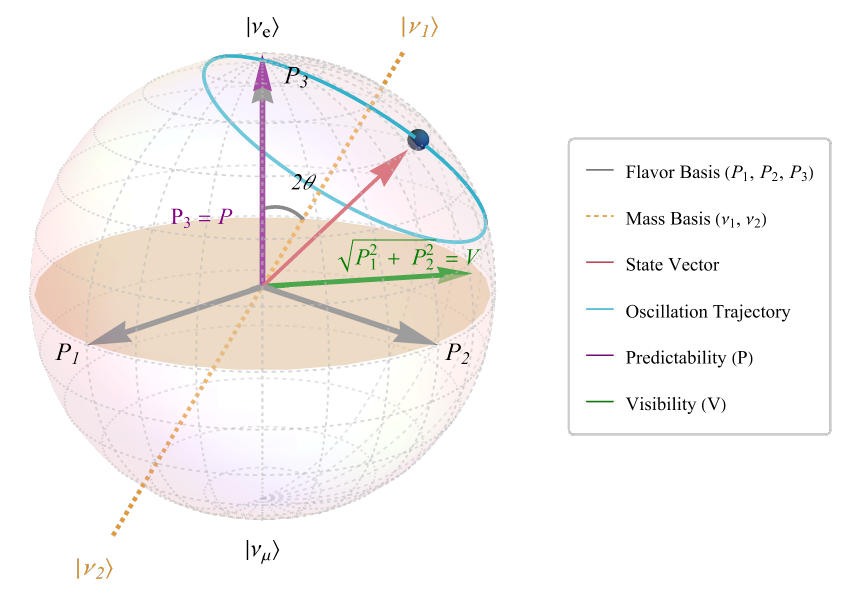}
    \includegraphics[width=0.50\textwidth]{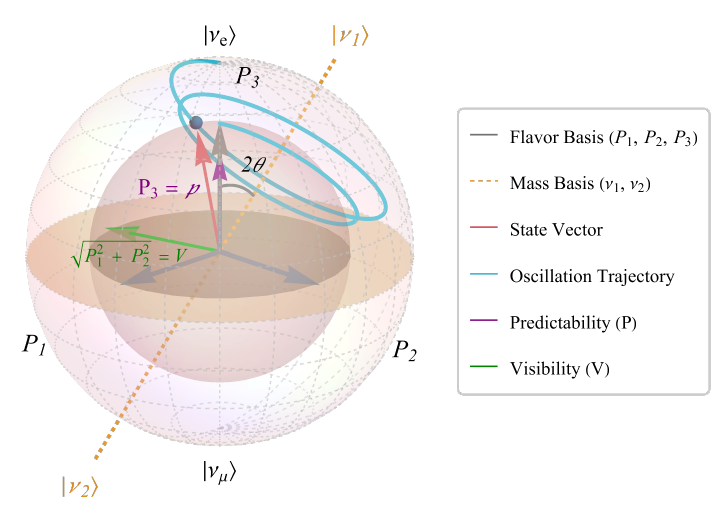}
    \caption{Geometric Bloch-sphere representation of two-flavor neutrino oscillations in the absence (upper panel) and presence (lower panel) of non-Hermitian neutrino decay.}
  	\label{diag:BLOCH}
  \end{figure}
\section{Discussion}
\label{sec:result}
Extending the analysis, we examine the geometric and numerical evolution of predictability, visibility, and linear entropy as functions of neutrino energy and propagation distance, focusing on the modifications induced by non-Hermitian decay dynamics. Since we consider neutrino decay in vacuum, we adopt the T2K baseline of \(L=295~\mathrm{km}\), for which terrestrial matter effects are subdominant. The benchmark values of the oscillation and decay parameters used in our numerical analysis are listed in Table~\ref{tab:params}. We first illustrate the evolution of the neutrino state using the Bloch-sphere representation. Figure~\ref{diag:BLOCH} shows the corresponding oscillation trajectories in the absence (upper panel) and presence (lower panel) of the non-Hermitian decay Hamiltonian, providing a geometric picture of the departure from unitary evolution.

The grey Bloch-vector axes, $(P_1^v, P_2^v, P_3^v)$, represent the flavor basis, with the electron and muon neutrino eigenstates, $\ket{\nu_e}$ and $\ket{\nu_\mu}$, located at the north ($P_3^v=+1$) and south (\(P_3^v=-1\)) poles, respectively. The shaded equatorial plane, defined by $P_3^v=0$, corresponds to an equal population of the two flavors, $P_{ee}=P_{e\mu}=1/2$. The orange dotted axis represents the mass basis, with $\ket{\nu_1}$ and $\ket{\nu_2}$ at its opposite ends. Its inclination by $2\theta$ with respect to the flavor axis reflects the correspondence between a rotation through $\theta$ in the two-dimensional Hilbert space and a rotation through $2\theta$ on the Bloch sphere.

For an initially produced flavor eigenstate, the Bloch vector $\mathbf{P}=(P_1^v, P_2^v, P_3^v)$, indicated by the red arrow, precesses around the mass-basis axis during propagation. In the absence of decay, unitary evolution preserves the Bloch-vector length, $R^{v^2}=(P_1^v)^2+(P_2^v)^2+(P_3^v)^2=1$. Consequently, its tip (dark blue dot) remains on the surface of the unit sphere and traces a circular trajectory (cyan curve). The flavor predictability, $\mathcal{P}=|P_3^v|$, is given by the longitudinal projection along the $P_3^v$ axis (purple arrow), whereas the interference visibility, $\mathcal{V}=\sqrt{(P_1^v)^2+(P_2^v)^2}$, is determined by the transverse projection onto the equatorial plane (green arrow). These two quantities satisfy the relation in Eq.~\eqref{eq:duality_v}
which geometrically expresses the wave-particle duality relation for a pure two-flavor neutrino state. 
While the Bloch vector $P(t)$ (red arrow) continues to precess around the tilted mass-eigenstate axis, its magnitude gradually decreases due to the exponential damping induced by decay, as illustrated in the lower panel of Fig.~\ref{diag:BLOCH}. As a result, its trajectory (cyan curve) follows an inward spiral, moving from the surface of the unit Bloch sphere towards its interior and eventually reaching the shaded sphere with a reduced squared radius, $R^{d^2}=|P(t)|^2<1$. The predictability, $\mathcal{P}^d=|P_3^d|$, and visibility, $\mathcal{V}^d=\sqrt{(P_1^d)^2+(P_2^d)^2}$, remain orthogonal projections of the Bloch vector. However, their magnitudes decrease under the decay dynamics, and their squared sum no longer saturates unity. The reduction in the squared Bloch-vector length, relative to the unitary case, is accounted for by the linear entropy, $\mathcal{E}^{d^2}=R^{v^2}-R^{d^2}$. This leads to the generalized triality relation of Eq.~\eqref{eq:triality_decay}, which preserves the complementarity relation in the presence of decay.

\begin{figure}[hbt!]
  	\centering
  	\hspace{-0.30cm}
    \vspace*{-0.30cm}
  	\includegraphics[width=0.49\textwidth]{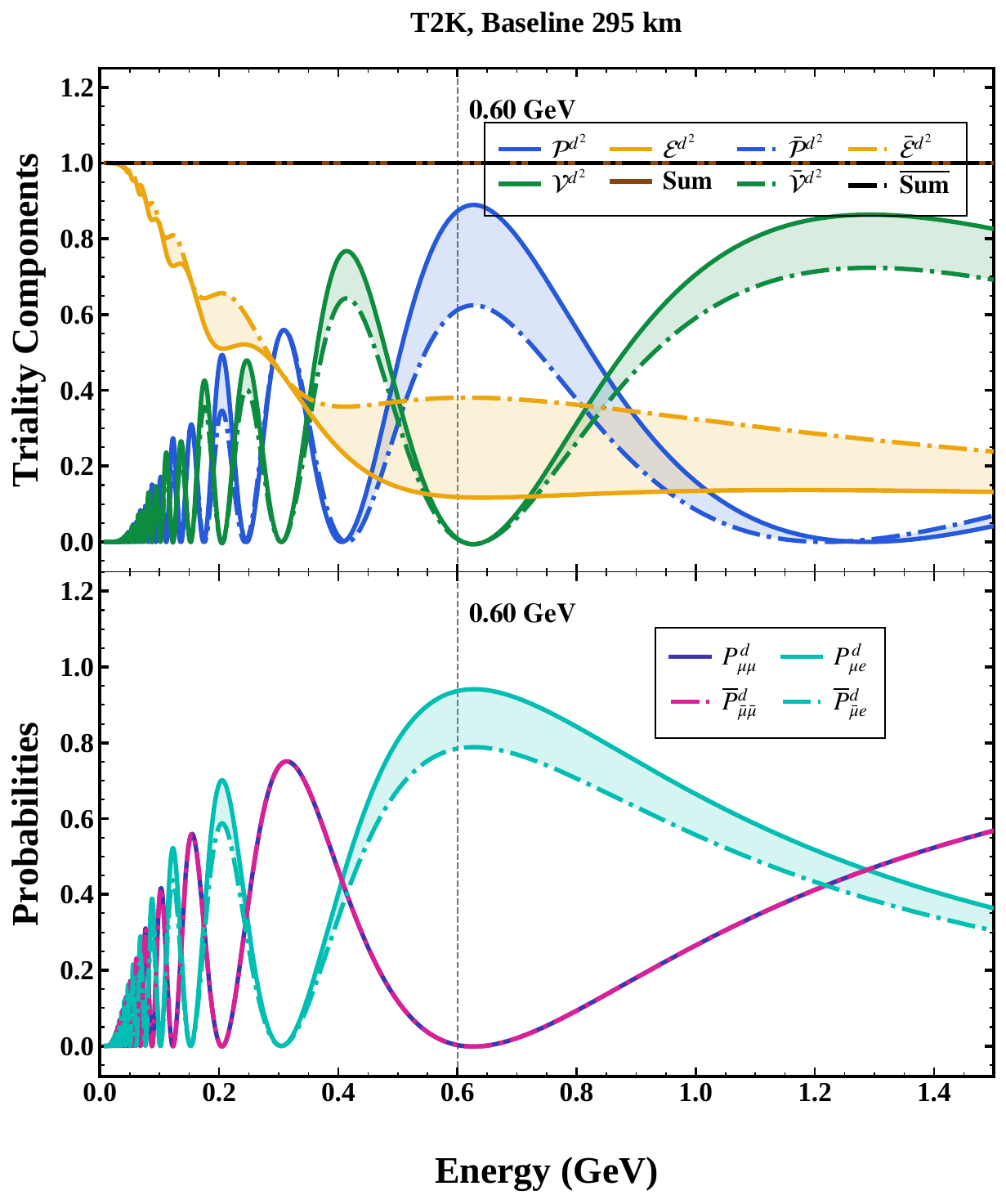}
   \caption{Energy dependence of the triality components (upper panel) and the corresponding flavor-transition probabilities (lower panel) for neutrino and antineutrino oscillations at the T2K baseline of $L=295~\mathrm{km}$. The solid and dash-dotted curves represent neutrino and antineutrino modes, respectively. The vertical dashed line marks the first oscillation maximum at $E=0.60~\mathrm{GeV}$. The upper panel shows the energy evolution of the individual triality contributions and their sum, while the lower panel displays the corresponding survival and appearance probabilities. The figure illustrates the complementary energy dependence of the triality components and their connection to the underlying oscillation probabilities.}
  	\label{T2K}
  \end{figure}

To illustrate the phenomenological implications of the decay-induced redistribution of quantum information, Fig.~\ref{T2K} shows the energy dependence of the triality components (upper panel) and the corresponding oscillation probabilities (lower panel) for the T2K baseline. The results are presented for both neutrinos (solid curves) and antineutrinos (dot-dashed curves).
The upper panel displays the squared predictability $\mathcal{P}^{d^2}$ (blue), squared visibility $\mathcal{V}^{d^2}$ (green), and linear entropy $\mathcal{E}^{d^2}$ (orange), together with their conserved sum, $\mathcal{P}^{d^2}+\mathcal{V}^{d^2}+\mathcal{E}^{d^2}=1$ (black). The lower panel shows the corresponding disappearance probability $P_{\mu\mu}^d$ (purple and magenta) and appearance probability $P_{\mu e}^d$ (cyan), illustrating their energy dependence in the presence of neutrino decay.
\begin{table}[t]
\caption{Benchmark oscillation and decay parameters adopted in the numerical analysis}
\label{tab:benchmark}
\centering
\small
\begin{tabular}{lll}
\hline\hline
Parameter & Description & Value \\
\hline
\multicolumn{3}{c}{\textbf{Oscillation Parameters}}\\
\hline
$L$ & Baseline & $295~\mathrm{km}$~\cite{T2K:2011ypd}\\
$\Delta m^2$ & Mass-squared difference & $2.56\times10^{-3}~\mathrm{eV}^2$~\cite{Esteban:2024eli}\\
$\theta$ & Mixing angle & $45^\circ$\\
\hline
\multicolumn{3}{c}{\textbf{Decay Parameters}}\\
\hline
$\xi$ & Decay phase angle & $\pi/4$~\cite{Chattopadhyay:2021eba}\\
$b$ & Diagonal decay element & $6.0\times10^{-5}~\mathrm{eV^2}/(2E)$~\cite{Chattopadhyay:2021eba}\\
$\eta$ & Off-diagonal decay element & $8.0\times10^{-5}~\mathrm{eV^2}/(2E)$~\cite{Chattopadhyay:2021eba}\\
\hline\hline
\label{tab:params}
\end{tabular}
\end{table}
The results confirm that the triality relation remains satisfied for both neutrinos and antineutrinos across the entire energy range considered. However, it is particularly interesting to analyze the behavior of these observables at the benchmark energy $E_{\nu}\sim 0.6~\mathrm{GeV}$ (marked by the vertical dashed line), which corresponds to the first oscillation maximum of T2K.
At this energy, the lower panel of Fig.~\ref{T2K} shows that the disappearance probabilities reach a minimum close to zero, $P_{\mu\mu}^d\simeq P_{\bar{\mu}\bar{\mu}}^d\simeq 0$, while the appearance probabilities attain their maxima, $P_{\mu e}^d=0.94$ and $P_{\bar{\mu}\bar{e}}^d=0.79$. This indicates that the initially produced $\ket{\nu_\mu}$ state undergoes almost complete conversion into the $\ket{\nu_e}$ state at the first oscillation maximum. Accordingly, the squared predictability reaches its maximum, with $\mathcal{P}^{d^2}\approx 0.89$ and $\bar{\mathcal{P}}^{d^2}\approx 0.63$, as shown in the upper panel. Geometrically, the evolved state approaches the $\ket{\nu_e}$ pole of the Bloch sphere, reflecting its predominantly flavor-like character.
In contrast, the flavor coherence becomes strongly suppressed as the disappearance probability approaches zero. Consequently, the visibility $\mathcal{V}^{d^2}$ reaches a minimum near $E_\nu\simeq 0.6~\mathrm{GeV}$, where the neutrino and antineutrino curves nearly coincide. In contrast, the visibility reaches its maximum, $\mathcal{V}^{d^2}\simeq 0.77$, around $E_\nu\simeq 0.42~\mathrm{GeV}$, where the appearance and disappearance probabilities intersect (upper panel of Fig.~\ref{T2K}). At this point, the two flavor states are equally populated, leading to vanishing predictability, $\mathcal{P}^{d^2}=0$, and maximal flavor coherence, corresponding to the strongest wave-like character of the neutrino state.

The linear entropy, $\mathcal{E}^{d^2}$ (yellow curve), exhibits a clear energy dependence governed by the inverse-energy scaling of the decay parameters $b$ and $\eta$. At low energies ($E_\nu\lesssim 0.3~\mathrm{GeV}$), the decay suppresses both predictability and visibility, driving the linear entropy towards unity and indicating a highly entangled nature of neutrino and environment. At higher energies ($E_\nu\gtrsim 0.6~\mathrm{GeV}$), the linear entropy decreases considerably, reaching $\mathcal{E}^{d^2}\approx 0.11-0.13$ for neutrinos and $\bar{\mathcal{E}}^{d^2}\approx 0.25-0.38$ for antineutrinos. Nevertheless, it remains nonzero throughout the considered energy range, reflecting the persistent loss of purity induced by non-unitary decay dynamics. This indicates that the neutrino–environment entanglement is more pronounced at lower energies and gradually weakens as the neutrino energy increases.
\begin{figure}[hbt!]
  	\centering
    \hspace{-0.30cm}
   \vspace*{-0.30cm} 	
  	\includegraphics[width=0.49\textwidth]{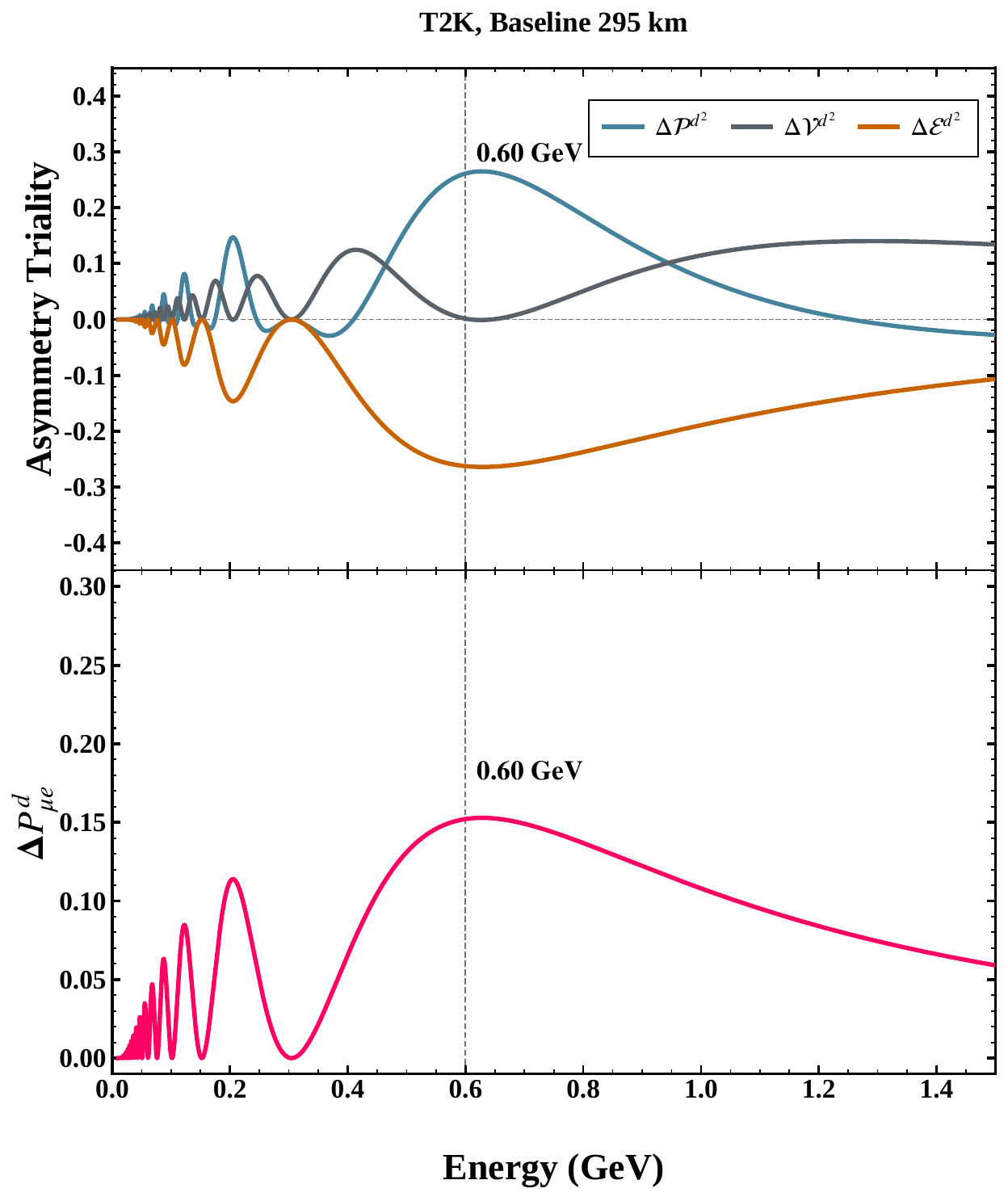}
    \caption{Energy dependence of the asymmetries in the three triality components (upper panel) and the corresponding $\nu_\mu\rightarrow\nu_e$ transition probability asymmetry (lower panel) at the T2K baseline of $L=295~\mathrm{km}$. The upper panel shows the asymmetries in predictability, visibility, and entanglement, denoted by $\Delta P^{d^2}$, $\Delta V^{d^2}$, and $\Delta E^{d^2}$, respectively. The lower panel displays the corresponding asymmetry in the appearance probability, $\Delta P_{\mu e}^{d}$. The vertical dashed line indicates the first oscillation maximum at $E=0.60~\mathrm{GeV}$, while the horizontal dashed line in the upper panel marks zero asymmetry. The figure highlights the distinct energy dependence of the individual triality contributions and their relation to the appearance probability asymmetry.}
  	\label{CP_T2K}
  \end{figure}
The shaded regions in Fig.~\ref{T2K} further highlight the differences between neutrino and antineutrino observables, carrying the signature of CP asymmetry. In particular, the lower panel shows a significant separation between the appearance probabilities \(P_{\mu e}^d\) and \(P_{\bar{\mu}\bar{e}}^d\), represented by the cyan band, which is largest around \(E_\nu\simeq 0.6~\mathrm{GeV}\). This indicates a significant CP-violating effect arising from the off-diagonal decay phase. It is worth noting that the decay phase does not affect the neutrino disappearance probability.
  The CP-violating effects are also reflected in the separation between the neutrino and antineutrino triality components, as shown in the upper panel of Fig.~\ref {T2K}. The predictability asymmetry, $\Delta\mathcal{P}^{d^2}$ (blue-shaded band), is largest around the first oscillation maximum, while the visibility asymmetry, $\Delta\mathcal{V}^{d^2}$ (green-shaded region), reaches its maximum near $E_\nu\simeq 0.42~\mathrm{GeV}$. In contrast, the linear-entropy asymmetry, $\Delta\mathcal{E}^{d^2}$ (yellow-shaded region), remains finite throughout the energy range considered.

\begin{figure}[hbt!]
  	\centering
    \hspace{-0.30cm}
    \vspace*{-0.30cm} 	
  	\includegraphics[width=0.49\textwidth]{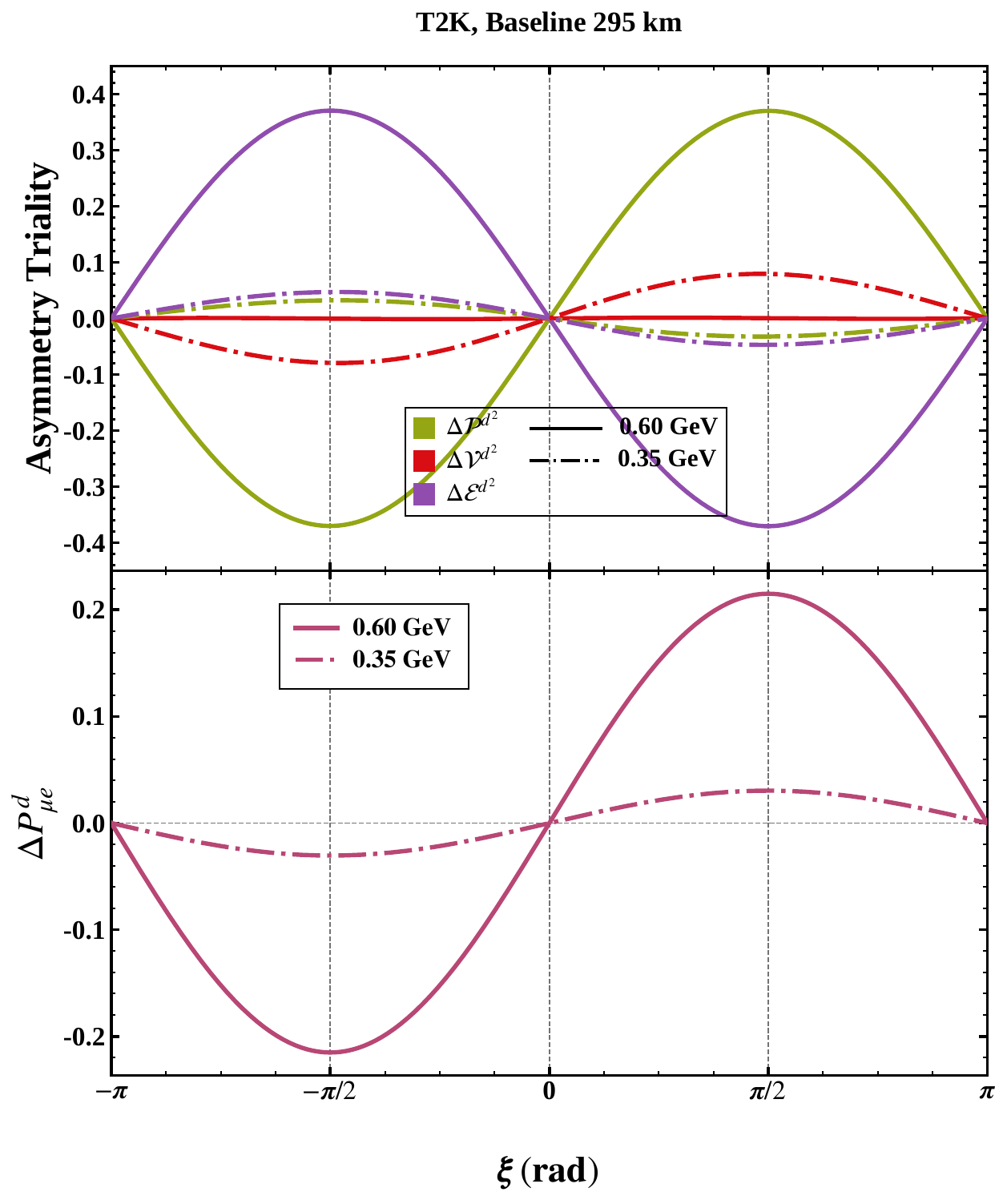}
    \caption{Dependence of the triality-component asymmetries (upper panel) and the $\nu_\mu\rightarrow\nu_e$ appearance-probability asymmetry (lower panel) on the phase parameter $\xi$ at the T2K baseline of $L=295~\mathrm{km}$. The upper panel shows the asymmetries in predictability $(\Delta P^{d^2})$, visibility $(\Delta V^{d^2})$, and entanglement $(\Delta E^{d^2})$, while the lower panel displays the corresponding appearance-probability asymmetry $\Delta P_{\mu e}^{d}$. The results are presented for $E=0.60~\mathrm{GeV}$ (solid curves) and $E=0.35~\mathrm{GeV}$ (dash-dotted curves). The vertical dashed lines mark $\xi=-\pi/2,\,0,$ and $\pi/2$, allowing the phase dependence of the different asymmetry contributions to be compared. The figure illustrates how the individual triality components respond differently to variations in $\xi$, in comparison with the corresponding asymmetry in the appearance probability. }
  	\label{AssymetryXi_T2K}
  \end{figure}

For a closer examination of these differences, Fig.~\ref{AssymetryXi_T2K} shows the energy dependence of the three triality asymmetries, $\Delta\mathcal{P}^{d^2}$ (blue), $\Delta\mathcal{V}^{d^2}$ (grey), and $\Delta\mathcal{E}^{d^2}$ (orange), in the upper panel, together with the appearance-channel CP asymmetry, $\Delta P_{\mu e}^d$ (crimson), in the lower panel. Since the triality relation holds independently for neutrinos and antineutrinos, their corresponding asymmetries satisfy the exact conservation identity of Eq.~\eqref{eq:triality_decay} throughout the energy range. 
At the first oscillation maxima, $\Delta P_{\mu e}^d$ achieves the peak value of $\Delta P_{\mu e}^d\approx 0.15$. Since $P_{\mu e}^d>{P}_{\bar\mu \bar e}^d$, the neutrino sector possesses a significantly larger $\mathcal{P}^{d^2}$ than the antineutrino sector, causing $\Delta\mathcal{P}^{{d}^{2}}$ to attain its maximum positive peak $\Delta\mathcal{P}^{{d}^{2}}\approx 0.26$. By the triality conservation law, the positive peak of $\Delta\mathcal{P}^{{d}^{2}}$ is balanced by a deep negative trough in the linear entropy asymmetry, $\Delta\mathcal{E}^{{d}^{2}}\approx -0.26$. This complementary behavior is consistent with the dependence of the predictability and linear-entropy asymmetries on the appearance-channel CP asymmetry, as established in Eqs.~\eqref{eq:P^2_CP} and \eqref{eq:E^2_CP}.

 To examine the role of the off-diagonal decay phase $\xi$ in generating CP violation, Fig.~\ref{AssymetryXi_T2K} shows the dependence of the triality asymmetries, $\Delta\mathcal{P}^{d^2}$, $\Delta\mathcal{V}^{d^2}$, and $\Delta\mathcal{E}^{d^2}$ (upper panel), together with the appearance-channel asymmetry $\Delta P_{\mu e}^d$ (lower panel), at the T2K baseline. We consider two representative energies, $E_\nu=0.6~\mathrm{GeV}$ (solid curves) and $E_\nu=0.35~\mathrm{GeV}$ (dash-dotted curves). 
 \begin{itemize}
     \item  The sinusoidal dependence follows from the phase transformation $\xi\rightarrow-\xi$ for antineutrinos, under which only the terms proportional to $\sin\xi$ contribute to the CP asymmetries. Consequently, all asymmetries vanish at the CP-conserving values $\xi=0,\pm\pi$ and attain their extrema at $\xi=\pm\pi/2$.
     \item Around the first oscillation maximum, the predictability and linear-entropy asymmetries reach approximately $\Delta\mathcal{P}^{d^2}\simeq\Delta\mathcal{E}^{d^2}\simeq0.37$, whereas the visibility asymmetry remains nearly zero. At the lower energy, all three asymmetries are smaller in magnitude but remain finite.
     \item A similar energy dependence appears in the appearance-channel asymmetry, which reaches $\Delta P_{\mu e}^d\approx0.2$ at $\xi=\pm\pi/2$, with a larger magnitude near the first oscillation maximum.
 \end{itemize}
The off-diagonal decay phase therefore affects both the oscillation probabilities and the triality components, leaving correlated CP-violating signatures in each. While the probability asymmetry captures the difference in neutrino and antineutrino appearance, the triality asymmetries offer further insight into the corresponding changes in flavor predictability, coherence, and entanglement.

\section{Conclusion}
\label{sec:conclusion}
In this work, we have explored wave–particle–entanglement complementarity in two-flavor relativistic neutrino oscillations in the presence of non-Hermitian decay dynamics. Using a basis-independent density-matrix and Bloch-vector formalism, we have established the generalized quantum triality relation, $\mathcal{P}^{{d}^{2}}+\mathcal{V}^{{d}^{2}}+\mathcal{E}^{{d}^{2}}=1,$ which provides a unified description of the three complementary contributions to the quantum state: flavor distinguishability ($\mathcal{P}^{{d}^{2}}$), quantum coherence ($\mathcal{V}^{{d}^{2}}$), and state mixedness ($\mathcal{E}^{{d}^{2}}$), quantified by the normalized linear entropy $\mathcal{E}^{{d}^{2}}$. In the standard unitary vacuum limit ($\Gamma\to0$), the global two-flavor neutrino state remains pure, with $\mathcal{E}^2(\rho_{\mu e}^v)=0$. Its Bloch vector undergoes circular precession along the surface of the unit Bloch sphere, maintaining $R^{v}=1$ and satisfying the conventional duality equality, $\mathcal{P}^{2}+\mathcal{V}^{2}=1$. Nevertheless, in the occupation-number representation, tracing over one flavor mode gives rise to nonzero local mixedness, quantified by $\mathcal{E}^2(\rho_e^v)=4P_{\mu \mu}P_{\mu e}$. 
When invisible neutrino decay is introduced, the active two-flavor subsystem undergoes non-unitary evolution. By embedding the active neutrino flavor modes ($\mathcal{H}_S = \mathcal{H}_e \otimes \mathcal{H}_\mu$) and the unobserved decay environment ($\mathcal{H}_E$) into a composite three-qubit Hilbert space $\mathcal{H}_{SE} = \mathcal{H}_e \otimes \mathcal{H}_\mu \otimes \mathcal{H}_E$, we formulated the time-evolved composite state of the neutrino and environment. 
Tracing over the environmental ancilla yields a trace-preserving reduced density matrix $\rho_S(t)$, which maps onto the two-dimensional active-flavor Bloch sphere via quantum state tomography. 
We showed that exponential diagonal damping contracts the Bloch vector along an inward spiral trajectory into the interior of the Bloch sphere, violating the two-component duality relation ($\mathcal{P}^{d^2} + \mathcal{V}^{d^2} < 1$). By applying the PPT criterion to the composite density matrix $\rho_{SE}(t)$, we proved that the partially transposed operator possesses a strictly negative eigenvalue, confirming that the loss of active-flavor purity originates from genuine neutrino--environment entanglement. Furthermore, we established the exact decomposition $\mathcal{E}^{d^2} =\frac{1}{2}\, C_{S\vert{}E}^2(\rho_S(t)) + P_D^2(t),$ demonstrating that the Bloch-sphere linear entropy $\mathcal{E}^{d^2}$ unifies two open-system mechanisms, quantum entanglement between the surviving neutrino state and the decay environment, quantified by the bipartite concurrence $C_{S\vert{}E}^2(\rho_S(t)) = 4P_D(t)[1 - P_D(t)]$, and the irreversible depletion of flavor population, given by $P_D^2(t)$. A key phenomenological finding of our study is that, in the absence of Majorana phase, non-Hermitian neutrino decay induces genuine CP violation even in two-flavor vacuum oscillations—where standard unitary evolution is strictly CP-conserving—via the sign reversal of the off-diagonal decay phase ($\xi \to -\xi$) between neutrinos and antineutrinos. Evaluating the oscillation probabilities and triality observables at the T2K baseline ($L = 295\text{ km}$), we demonstrated that at low energies ($E \lesssim 0.3\text{ GeV}$), strong exponential damping suppresses both $\mathcal{P}^{d^2}$ and $\mathcal{V}^{d^2}$, driving $\mathcal{E}^{d^2} \to 1$ as the state approaches the maximally mixed center of the Bloch sphere. At the T2K first oscillation maximum ($E \simeq 0.6\text{ GeV}$), where $P^d_{\mu\mu} \approx 0$ and $P^d_{\mu e}$ peaks ($P^d_{\mu e} = 0.94$, $P^d_{\bar{\mu}\bar{e}} = 0.79$), the neutrino state approaches the $\vert{}\nu_e\rangle$ pole of the contracted Bloch sphere, so that flavor predictability attains its global maximum ($\mathcal{P}^{d^2} \approx 0.89$, $\bar{\mathcal{P}}^{d^2} \approx 0.63$) while visibility drops to a near-zero minimum ($\mathcal{V}^{d^2} \approx 0$). Conversely, at the equal-population intersection points ($P^d_{\mu\mu} = P^d_{\mu e}$, around $E \simeq 0.42\text{ GeV}$), predictability vanishes ($\mathcal{P}^{d^2} = 0$) and visibility reaches its prominent maximum ($\mathcal{V}^{d^2} \approx 0.77$). Our analysis is followed by the phenomenological investigation of decay-induced CP asymmetries and exact triality conservation, which shows the appearance channel exhibits a pronounced CP-odd asymmetry ($\Delta P^d_{\mu e} \propto \sin\xi$) peaking at $\Delta P^d_{\mu e} \approx 0.15$ (for $\xi = \pi/4$) and $\Delta P^d_{\mu e} \approx 0.20$ (for $\xi = \pm\pi/2$) near $E \simeq 0.6\text{ GeV}$. This flavor-conversion asymmetry is accompanied by correlated CP asymmetries in predictability ($\Delta\mathcal{P}^{d^2}$), visibility ($\Delta\mathcal{V}^{d^2}$), and entanglement mixedness ($\Delta\mathcal{E}^{d^2}$), which obey the exact conservation identity $\Delta\mathcal{P}^{d^2}(E) + \Delta\mathcal{V}^{d^2}(E) + \Delta\mathcal{E}^{d^2}(E) = 0$ at all energies and phases. At the CP-conserving values $\xi = 0, \pm\pi$, all probability and triality asymmetries vanish identically, whereas at $\xi = \pm\pi/2$ they attain their maximum amplitude. Near the first oscillation maximum ($E \simeq 0.6\text{ GeV}$), where the visibility asymmetry vanishes ($\Delta\mathcal{V}^{d^2} \approx 0$), the enhanced electron-neutrino appearance produces a large positive predictability asymmetry ($\Delta\mathcal{P}^{d^2} \approx +0.26$ for $\xi = \pi/4$, reaching $\approx +0.37$ for $\xi = \pi/2$) that is balanced by an equal and opposite negative trough in the entanglement asymmetry ($\Delta\mathcal{E}^{d^2} \approx -0.26$, reaching $\approx -0.37$ for $\xi = \pi/2$), indicating stronger decay-induced entanglement with the environment in the antineutrino sector. In contrast, around $E \simeq 0.42\text{ GeV}$ and at higher energies ($E \gtrsim 0.8\text{ GeV}$), $\Delta\mathcal{P}^{d^2}$ diminishes and the visibility asymmetry $\Delta\mathcal{V}^{d^2}$ provides the dominant compensating contribution. These results demonstrate that quantum triality asymmetries provide a complete quantum-informational diagnostic of non-Hermitian CP violation—tracking how CP-odd effects alternate among particle-like flavor distinguishability, wave-like quantum coherence, and system--environment entanglement across the neutrino energy spectrum. The framework developed here establishes a foundation for future extensions to visible neutrino decay, wave-packet decoherence, and three-flavor oscillations in matter at next-generation long-baseline experiments such as DUNE and Hyper-Kamiokande. The generalized triality relation therefore provides a useful analytical and geometric framework for probing non-unitary evolution, decoherence, and CP asymmetries in neutrino systems.
\section{Acknowledgement}
Rajrupa Banerjee would like to thank the Ministry of Electronics and IT for the financial support through the Visvesvaraya fellowship scheme for carrying out this research work. SP acknowledges the financial support under MTR/2023/000687 funded by SERB, Govt. of India. 
\bibliographystyle{apsrev4-2}
\bibliography{triality}
\end{document}